# Living Evidence: a large language model-assisted platform for traceable, continuously updated evidence synthesis

Mengshan Zhao, PhD[1*], Hao Dai, PhD[2*], Haoran Ding, PhD[2], Tien-yu Chang, MS[2], Grace Schmitt, BS[3], Grace Montana, BS[3], Jiale Zhang, MS[2], Shuyan Luo, MS[1], Xing He, PhD[2], Jingchuan Guo, MD, PhD[1,4] Jiang Bian, PhD[2,4]

*The two authors contributed equally and serve as co-first authors.

[1] Department of Pharmacy Practice, Purdue University College of Pharmacy, Indianapolis, IN, USA

[2] Department of Biostatistics & Health Data Science, Indiana University School of Medicine, Indianapolis, IN, USA

[3] Indiana University School of Medicine, Indianapolis, IN, USA

[4] Center for Biomedical Informatics, Regenstrief Institute, Indianapolis, IN, USA

**Corresponding authors**:

Jiang Bian, PhD bianji@iu.edu

Affiliation: Department of Biostatistics & Health Data Science, Indiana University School of Medicine, Indianapolis, IN, USA

Center for Biomedical Informatics, Regenstrief Institute, Indianapolis, IN, USA

# ABSTRACT

**Objective:** To build and validate the Living Evidence, an open-source platform that uses large language models to retrieve evidence from literature search to a dashboard of comparable findings.

**Materials and Methods:** The researcher sets the question and makes the final decisions. The platform finds studies, extracts each estimate with a supporting quote and checks it against the source, codes populations, drugs and outcomes to standard vocabularies (SNOMED CT, RxNorm and Anatomical Therapeutic Chemical classes), and groups the estimates into clinical questions, without pooling them. In screening, extraction, source checking and coding, two models work independently and a third adjudicates. We ran it on observational studies of glucagon-like peptide-1 receptor agonists and cancer.

**Results:** Of 371 initial records, the platform included 109 studies and kept 3,726 effect estimates. Those that fitted a clinical question formed 459 questions, 97 of them with two or more studies. Screening sensitivity was 81.6% (95% CI, 73.9%-87.4%) and specificity 97.2% compared to the human reviewers. On 15 randomly sampled papers, the platform extracted 88.9% of the estimates printed in the articles. The source check confirmed 98.3% of estimates. Reviewers accepted 17 of 20 adjudicated codes (85%).

**Conclusion:** Living Evidence makes evidence synthesis faster to run and easier to keep up to date: it finds and reads the literature, organizes the results by clinical question, and keeps every estimate traceable to its source, while researchers make the final decisions. Released as open-source software, it offers a practical tool for building and maintaining living evidence syntheses.

# INTRODUCTION

Evidence syntheses take long to produce and age quickly. A systematic review takes a mean of 67.3 weeks from registration to publication,[1] and in one survival analysis 23% of reviews showed a signal for updating within 2 years.[2] Living systematic reviews add studies as they appear,[3, 4] and guidance exists for conducting and reporting them,[5, 6] but each update still repeats screening and data extraction by hand.

Observational evidence is harder still to keep current. The effect of glucagon-like peptide-1 receptor agonists (GLP-1 RAs) on cancer risk, for example, is examined in observational studies that differ in data source, comparator and analysis and do not agree. For thyroid cancer, a French case-control study reported a hazard ratio of 1.58 (95% confidence interval [CI], 1.27-1.95) for 1 to 3 years of use,[7] and a Scandinavian cohort study reported 0.93 (95% CI, 0.66-1.31) against dipeptidyl peptidase-4 inhibitors.[8] Such papers report many adjusted estimates, for several comparators, subgroups and sensitivity analyses. A reader who wants the current evidence for one drug class, one comparator and one cancer has to assemble it from dozens of papers.

Software now supports parts of this work. Rayyan and ASReview rank records for the screener,[9, 10] RobotReviewer assesses risk of bias in trial reports,[11] and Trialstreamer and the COVID-19 Living OVerview of Evidence were built to keep collections of articles current.[12, 13] Data extraction resisted automation [14, 15] until large language models (LLMs) became available. One LLM extracted data elements from randomized trials with 96.3% accuracy,[16] and in a prospective study LLM-assisted extraction reached 91.0% against 89.0% for human extraction alone.[17] Two LLMs that check each other have extracted data for living reviews,[18] TrialMind chains search, screening and extraction,[19] and otto-SR, described in a preprint, reports a screening sensitivity of 96.7% and an extraction accuracy of 93.1%.[20] For observational studies, the one evaluation we found reported 92.6% accuracy across 24 data elements but 62.4% for adjusted effect estimates with their CIs, the lowest of the 24.[21]

Automating single steps does not give a synthesis that stays current. A platform for that purpose has to cover the path from search to synthesis, make findings from different studies comparable, keep every number traceable to its source, take in new studies without repeating earlier work, and be open to any research group. Table 1 compares existing systems against these requirements.

Comparability is the requirement met least often. Two studies can be compared only when they address the same question,[28, 29] which requires populations, drugs and outcomes in the same terms. Observational data networks achieved this for patient records with standard vocabularies.[30, 31] Among the other systems in Table 1, only Trialstreamer assigns standard terms (Medical Subject Headings, from trial abstracts), and none is documented as coding extracted findings to SNOMED CT, RxNorm or the Anatomical Therapeutic Chemical (ATC) classification. LLMs asked to write codes do poorly (GPT-4 produced the exact ICD-10-CM code for 33.9% of descriptions).[32] Choosing among retrieved concepts is more promising: one agent’s first SNOMED CT choice was correct for 70.1% of clinical phrases, and coders who saw its candidates did better than coders alone (86.8% against 83.7%).[33]

LLM output also has to be checked. A scoping review of 37 articles concluded that LLMs were not yet ready for use in systematic reviews.[34] In one comparison most errors of a model used with a PDF plug-in came from the plug-in,[35] so a researcher needs to be able to trace every number to its source. Access is limited as well. For the two systems in Table 1 whose providers describe the whole path from search to synthesis, Nested Knowledge and otto-SR, we found no public code.

## OBJECTIVE

We built Living Evidence, an open-source platform for synthesizing evidence from observational studies. By synthesis we mean bringing together, for each clinical question, the studies that address it with one comparable estimate per study, a form of synthesis without meta-analysis.[36] We describe the platform, evaluate its stages against human reviewers, report its fees and run time, and demonstrate it on GLP-1 RAs and cancer.

## MATERIALS AND METHODS

### Platform design

A project in Living Evidence starts from a protocol and ends in a dashboard (Figure 1), through eight steps in three stages: find, extract and synthesize (Table 2). The researcher sets the question, confirms each paid step and can overrule any decision. Every step writes to one project store, so an estimate on the dashboard can be followed back to the sentence or table cell that reports it.

Two design rules apply throughout. Where LLMs screen, extract, check findings against the source, code or classify, two models from different vendors work independently and a third adjudicates their disagreements. Records and findings that a step cannot settle are kept and flagged for the researcher, and a finding that fails a check is not corrected by the platform.

The platform is written in Python and runs on the researcher’s own computer, through a web application or a command-line interface. It needs a free download of the vocabularies and an account with OpenRouter, the service that runs the language models. The models can be exchanged. Before each paid step the web application shows the estimated fees and waits for the researcher to confirm, and a run stops when the project’s budget is reached.

## Find: Protocol, Find & screen, and Full text

The researcher writes a protocol with the research question, the population, intervention, comparator, outcomes and study designs (PICOS), and the eligibility criteria. The platform drafts the criteria and a PubMed query, which the researcher edits and confirms.

A rule-based filter then removes the study designs that the protocol does not admit, and two models judge the title and abstract of each remaining record, with a third to settle disagreements. The researcher can change any decision by hand.

Each included study’s identifiers are verified against PubMed and Crossref. Full text comes from files supplied by the researcher, from the PubMed Central open-access subset, or from open-access copies located through Unpaywall and OpenAlex.

## Extract: findings, source check and completeness check

Estimates printed only in images are invisible to text extraction. Before extraction, an optional command therefore has two vision-capable models transcribe each figure and table image into a text table, and a value is kept only where both models read the same digits.

The unit of extraction is one effect estimate, that is, a point estimate with its CI for one population, intervention, comparator and outcome in one analysis. We call the stored record of an estimate, with its labels and quotes, a finding. A first call writes a short study summary that accompanies every later call, so that estimates from different parts of an article are labeled consistently. For each segment of the text, two models independently draft findings, with a verbatim quote for every field and the type of analysis (main, subgroup or sensitivity). The adjudicating model reconciles the drafts and drops those that do not belong, for example results quoted from other studies. It writes no values of its own. Findings outside the protocol’s scope are stored and marked.

In a separate source check, two models each receive a finding with the passages around its quotes and classify it as verified, as a mismatch (the source gives a different value or label) or as unsupported (the source does not contain it). A third model adjudicates, and a rule then fails any finding whose CI cannot be found in the source text.

Papers often print one estimate several times. Fixed rules keep one finding per estimate and set the repeats aside; pairs that only might be the same are listed, never merged. After each study is extracted, a completeness check compares every ratio stated in its title and abstract with its findings by fixed rules; a model sees only the results that the rules cannot match, and those still unmatched are listed, so that the researcher can extract the study again or add the finding by hand with its source passage. Neither function was evaluated here.

## Synthesize: terms, estimates, questions and dashboard

To make findings comparable across studies, Standardize terms codes each population, intervention, comparator and outcome to the Standardized Vocabularies of Observational Health Data Sciences and Informatics (OHDSI),[30] with SNOMED CT for conditions, procedures and observations, RxNorm for drug ingredients and ATC for drug classes. For each distinct label, two models choose among concepts retrieved from the vocabularies or answer that none fits, a third adjudicates, and none of them writes a code itself. Composites such as obesity-associated cancers keep each study’s own definition.

In Classify estimates, two models and an adjudicator record the type of analysis, degree of adjustment and reference group. Group by question then applies fixed rules. Findings form a clinical question when they share a population group, an intervention class, a comparator class and an outcome group, as defined in a topic profile, a file written for each review topic. Every ratio is expressed as the study drug (here, GLP-1 RA) versus the comparator, and one estimate per study is selected, preferring main analyses, whole populations and fully adjusted estimates. An estimate whose direction is unclear is not shown as a result. Outcomes that mix cancer with something else, such as cirrhosis or liver cancer, form separate questions, and benign conditions are left out. Hazard, risk, odds and rate ratios are shown separately and nothing is pooled, because observational estimates that differ in design and adjustment should not be combined without scrutiny.[29, 37]

For each question the dashboard shows the studies side by side with the selected estimate, its CI, the data source, the rule that selected it and the source quote. The researcher can approve, reject or correct any finding, and these decisions persist across reruns. The dashboard is one file that opens in any browser. A whole project can be shared as a package, which a colleague opens without paying for model calls.

## Living update and availability

Refresh repeats the saved search for records added since the previous search date and takes the new studies through to the dashboard. Stored findings, completeness checks, codes and classifications are reused. The code will be released openly (see Data Availability).

## Evaluation

### a. Use case and run

We evaluated the platform on one review question: among adults with type 2 diabetes, overweight or obesity, does use of a GLP-1 RA affect the risk of cancer or outcomes after cancer, as estimated from real-world data? The protocol admitted observational studies and excluded randomized trials (Supplementary Methods 1 and 2). PubMed was searched for the preceding 10 years on August 31, 2026, and the records were screened on the same date. Extraction and the source check ran on December 18 and 19, 2026, on one frozen version of the platform (Supplementary Table S2). Reporting follows

TRIPOD-LLM,[38] the position statement on artificial intelligence in evidence synthesis [39] and, for the flow of records, PRISMA 2020.[40]

## b. Reference standards and measures

*Find.* Two reviewers independently screened the titles and abstracts of all 371 records in Covidence and resolved disagreements by discussion. The primary measure was sensitivity, the share of eligible records that the platform included. We also computed specificity, precision and F1.

*Extract.* Four trained annotators followed written rules (Supplementary Methods 8) to record every effect estimate, with its CI and labels, from random sampled 25 of the included papers (Supplementary Table S3). All four annotated five papers independently. Two people annotated 3 of the other 20 papers and one person annotated 17, with a check by a second. Five of these 20 were used to develop the prompts and settings (the development papers). The other 15 and the five papers with four annotators formed the test set, which was scored only after the version was frozen and the scoring rules were locked. Eleven test papers had been used in an error analysis of an earlier version before the two sets were separated.

A finding matched a reference estimate when both had the same effect measure, point estimate and CI bounds as printed. Each reference estimate could be matched only once, and only findings confirmed by the source check were counted. A reference estimate was available to the platform if it was printed in the article text or in a table transcribed from the article’s images.

On the 15 test papers with one reference annotator, the primary measure was recall, the share of reference estimates that the platform matched, for available estimates, for all estimates and for main analyses alone. Precision was the share of the platform’s findings that matched a reference estimate or that a reviewer found in the article. Two models and an adjudicator rated whether the labels of matched estimates named the same things as the reference. We used recall and not kappa because extraction has no countable true negatives.[41]

Human extraction contains errors of its own,[42, 43] so on the five papers that all four had annotated, each annotator served in turn as the reference, and the platform’s recall was compared with that of the other annotators. We also scored an earlier version of the platform (October 2026) with the same rules, and traced every missed estimate to the step that lost it. For the source check we report the shares of findings confirmed, of incorrect values flagged and of correct values rejected.

*Synthesize.* The coding check covers the hardest labels, those on which the two models disagreed. In a coding run on the October 2026 extraction, the adjudicator decided 85 of 1,374 labels (6.2%), and 20 of its decisions were sampled at random, stratified by label type. Two reviewers, who were not told its choice, independently rated every option on offer as acceptable (correct, or slightly too broad or too narrow) or wrong, and settled differences by consensus. A code counted as accepted when the chosen option was rated acceptable, and an answer that no concept fitted only when every option was rated wrong. We report the share accepted and the reviewers’ agreement before consensus (percentage agreement, Cohen’s kappa [44] and Gwet’s AC1 [45]).

### c. Fees, run time and analysis

Model usage fees were taken from the record returned with each call. Run time is the sum of call latencies for extraction and the source check, whose calls ran one at a time. One annotator recorded the time spent on five papers. CIs for proportions are Wilson intervals, and CIs for extraction measures come from a bootstrap that resamples papers.[46] The counts of test papers by level of recall were added after scoring. The study used published articles only and involved no human participants.

# RESULTS

## The run

The search returned 375 records, 371 after deduplication. The platform included 109 studies, and we obtained the full text of all of them, 57 as open copies found by the platform and 52 as files that we uploaded. The accuracy results for extraction come from a frozen run (3,565 findings; Figure 2; Supplementary Table S6). The other counts, fees and times describe the complete project.

The platform extracted 4,240 findings and set 514 aside as repeats, leaving 3,726, a median of 23 per paper (interquartile range, 17-41; range, 4-300). Hazard ratios accounted for 3,119 (83.7%), and 3,529 (94.7%) carried a CI. The protocol’s scope covered 2,833 findings (76.0%), and most of the others concerned non-cancer outcomes or other drugs reported in the same papers. We corrected 21 findings by hand. The completeness check found a matching finding for 337 of the 339 numeric results stated in the abstracts; the other two, both in one paper, had been missed by extraction.

## Find: screening

The reviewers judged 125 of the 371 records eligible. The platform included 102 of them (sensitivity 81.6%) and wrongly included 7 others (Table 3; Supplementary Table S4). The two screening models disagreed on 41 of the 109 inclusions (37.6%), which were flagged.

## Extract: extraction and source check

On the five development papers, 201 reference estimates were available to the platform, 50 of them only in images. It extracted all but 2 (Table 3; Supplementary Table S7), an optimistic result because the prompts were tuned on these papers.

On the 15 test papers with one reference annotator, recall on available estimates was 88.9%, against 41.6% for the earlier version, and recall on main analyses was similar (Table 3). Recall on available estimates was at least 80% in 13 papers, at least 90% in 12 and 100% in 9.

Recall on all reference estimates was 46.7%, largely because 364 of the 768 were not available. Of these, 225 had been given only in supplementary files and 139 only in figures that the image step did not transcribe (118 in one paper whose images could not be downloaded). The other 45 missed estimates were printed in the text but not extracted, and none was rejected by the source check. One paper whose tables print two estimates for each result (uncalibrated and calibrated), of which the platform kept one, accounts for 24 of them. Another 15 came from a segment in which one drafting model’s output exceeded its length limit.

Of the platform’s 587 findings on these papers, 61.2% matched a reference estimate. The models rated almost every label of matched estimates as naming the same thing as the reference (Table 3).

Against each of the four annotators in turn, the platform’s recall on available estimates was 75.3%, and the annotators’ recall against one another was 67.8% (Table 3, Figure 3). For main analyses the order was reversed, 72.8% against 85.7%, because one paper’s results table gives a risk ratio and a hazard ratio for each outcome and the platform kept only the hazard ratio.

The source check confirmed 98.3% of the 3,565 findings and flagged 61, 36 as mismatches and 25 as unsupported (Supplementary Table S5). The two checking models disagreed on 134 findings (3.8%). On the 20 test papers it flagged 18 of 742 findings, of which 16 matched no reference estimate. It rejected 1 of the 460 findings whose values matched a reference estimate, and the same values were confirmed in another finding from that paper.

## Synthesize: coding, grouping and dashboard

Standardize terms assigned a standard concept to 2,475 of 2,564 distinct labels (96.5%), with the two models in agreement on 89.9% of the labels that both had judged. We settled 16 labels ourselves. Of the 20 sampled labels that the adjudicator had decided, the reviewers accepted the code for 17 (85.0%). Two of the other three were answers that no concept fitted although the reviewers judged an offered concept acceptable, so the finding stayed uncoded rather than miscoded, and one was a wrong choice for recurrence-free survival.

Grouping produced 459 clinical questions, 97 of them with two or more studies, from 2,429 of the 3,726 findings. Figure 4 follows one question, the risk of thyroid cancer with GLP-1 RAs against dipeptidyl peptidase-4 inhibitors in type 2 diabetes, from the search to the dashboard, where 8 studies contribute one hazard ratio each. A ninth is listed without an estimate because the direction of its ratios is unclear.

## Fees and time

Image reading, extraction and the source check cost US$1.00 per paper in model usage fees (US$109.04 in total), or US$0.026 per finding. The timed calls took about 7 minutes

per paper and needed no attendance. Standardizing the terms cost US$2.40. The one annotator who recorded their time spent 13.5 hours on five papers with 297 estimates, a median of 2.5 hours per paper (range, 1.5-4.5) or about 2.7 minutes per estimate.

# DISCUSSION

## Main findings

Living Evidence carried one review question about a fast-moving drug class from a PubMed search to 3,726 effect estimates from 109 observational studies, each tied to a verbatim quote and checked against its source. Of those studies, 83% had been published since 2024, so a review completed before then would now lack most of the evidence. The stages were not equally reliable. Extraction recovered 88.9% of the estimates printed in the test papers, more than twice the share of a version two months older, whereas screening missed 23 of 125 eligible studies. Where the two coding models disagreed, reviewers accepted 17 of the 20 codes that the adjudicator chose.

## What the platform adds

Extraction alone would leave a reader with thousands of estimates in the wording of 109 papers. Coding makes them comparable. Because the models choose codes from retrieved concepts instead of writing them,[32, 33] findings from different papers can be grouped into the same clinical question by rule, and the rule can be inspected and changed. None of the other systems in Table 1 is documented as doing this. The platform does not pool the estimates. It shows the studies that answer a question side by side and leaves to the researcher the judgment of whether they are similar enough to combine.[29]

What is specific to a review topic sits in the protocol and the topic profile, so the same platform can be pointed at another question, although we tested only one.

## Accuracy in context

Screening sensitivity was 81.6%, where a preprint reports 96.7% for an LLM workflow and 81.7% for human reviewers.[20] The figures are not directly comparable, because that study took the original reviews’ decisions after full-text screening as its reference and we took a consensus on titles and abstracts. A study lost at screening is lost to every later step, so we do not recommend unattended screening with the present settings. The platform’s inclusions were reliable (precision 93.6%).

The one earlier evaluation of LLM extraction in observational studies reported 62.4% accuracy for adjusted estimates with CIs,[21] against more than 90% for data elements in studies of interventions.[16, 17] That evaluation scored accuracy per data element and we scored recall of complete estimates, so the comparison is approximate. On our test papers, access to the source cost more estimates than reading did: 364 were given only in supplementary files or untranscribed figures, and 45 were printed in the text but missed. Locking the test set before tuning prompts went unreported for 99.8% of 440 tasks in earlier evaluations.[47] We fixed the version and the scoring rules before scoring the test papers, but 11 of them had informed earlier changes.

## Where the researcher is still needed

Screening can be a first pass, provided the researcher reads the records that the platform excluded (262 titles and abstracts in the use case). The researcher should also check flagged findings and add estimates reported only in supplementary files, which the platform does not read. A check of extraction can concentrate on papers that print two estimates per table row, give results only in figures, or report so many estimates in one passage that a model’s output is cut off, because missed estimates clustered there. For coding, the check can start with composite outcomes and with the labels on which the two models disagreed, about 6% in the earlier run.

## Limitations and next steps

This study has several limitations. First, we evaluated the pipeline on observational studies only; its performance on randomized trials is untested. Second, the search, the citation check, and image reading were not compared with a human reference, and eligibility was judged on titles and abstracts only. Third, accuracy was measured against human annotation in 25 randomly sampled papers, so accuracy in the remaining studies was not verified. Finally, the results apply to one set of models at one date. We did not compare other models, and identical calls did not always return identical output during development, so a rerun may not reproduce our results exactly.

Next we will run an update of the use case, evaluate the platform on a second review question and on randomized trials, and add statistical pooling within a question for estimates that the researcher judges combinable.

## CONCLUSION

Living Evidence is an open-source platform that carries a review question from the PubMed search to a dashboard of effect estimates grouped by clinical question, each linked to the passage that reports it. For GLP-1 RAs and cancer it extracted and checked 3,726 estimates from 109 studies for about US$1 per paper in model fees, and it recovered 89% of the estimates printed in test papers. Screening missed about one eligible study in five and should be paired with a human check of excluded records.

## ACKNOWLEDGMENTS

The language models named in Table 2 are part of the platform under study. In addition, Claude (Anthropic) was used to help write analysis and figure code and to draft and edit this manuscript. The authors reviewed all content and take responsibility for it.

## AUTHOR CONTRIBUTIONS

Mengshan Zhao: methodology, software, investigation (screening, annotation). Haoran Ding: methodology, software, investigation (screening), validation (grouping review). Tien-yu Chang: investigation (annotation), validation (grouping review). Jiale Zhang: investigation (annotation). Grace Timm: investigation (annotation), validation (coding check). Grace Montana: validation (coding check). Hao Dai: methodology, writing. Shuyan Luo: software. Jingchuan Guo and Jiang Bian: supervision. All authors: review and approval of the final version.

## CONFLICT OF INTEREST STATEMENT

Not reported.

## DATA AVAILABILITY

The code will be released openly at https://github.com/Throwfox/living-evidence. A read-only demonstration of the platform on the use case is available at https://demo.living-evidence.fyi. The vocabularies are downloaded separately from OHDSI Athena under their own licenses.

**Table 1.** Existing systems for evidence synthesis and Living Evidence, by requirement

| System | Study designs | Search through synthesis | Standard vocabularies | Traceability to the source | Living updates | Access and cost |
| --- | --- | --- | --- | --- | --- | --- |
| **Covidence** [22]<br>Review platform | Any; its classifier tags randomized trials only | Partial: no search or synthesis; ranks records and suggests extractions for reviewers | Not stated | Partial: a supporting quote where available | Not stated | Commercial; US$339 per review per year |
| **ASReview LAB** [10]<br>Screening tool | Any | Screening only: ranks records for the reviewer | No extraction step | No extraction step | Not stated | Free; open source |
| **Nested Knowledge** [23]<br>Review platform | Any | Yes: search to dashboard, with screening and extraction support | Not stated; tags defined by the user | Yes, for automated extraction: values link to the source table | Yes: scheduled searches | Commercial; from US$295 per user per month |
| **Elicit** [24, 25]<br>Research assistant | Any | Partial: search, screening, extraction and a report; no meta-analysis stated | Not stated | Yes: supporting quotes | Partial: scheduled Routines look for new evidence and can update earlier work | Commercial; US$49 per user per month with systematic reviews |
| **Trialstreamer** [12]<br>Living database | Randomized trials only | Partial: finds trial reports and extracts PICO text, sample size and risk of bias from abstracts; no synthesis | Partial: MeSH terms | Partial: snippets of the abstract | Yes: daily, as published in 2020 | Public code without a stated license; website not reachable |
| **TrialMind** [19]<br>LLM pipeline | Trials and observational studies, mainly oncology | Partial: search, screening and extraction; pooling with the user | Not stated | Yes: outputs point to the source text | Not stated | Open source; fees not reported |
| **otto-SR** [20, 26]<br>LLM workflow, now a hosted service | Mixed; not reported by design | Yes, by its website: search to meta-analysis; the preprint tests screening, extraction and risk of bias | Not stated | Yes, by its website: citations to the full text | Partial: searches can be updated; the preprint updated 12 Cochrane reviews once | No public code found; fees not published |

| System | Study designs | Search through synthesis | Standard vocabularies | Traceability to the source | Living updates | Access and cost |
|---|---|---|---|---|---|---|
| **Evidence Triangulator** [27]<br>LLM pipeline | Trials, Mendelian randomization and observational studies | Partial: direction of effect from titles and abstracts, then agreement across designs | No | Not stated | No | Open source; fees not reported |
| **Living Evidence**<br>This study | Observational studies; randomized trials untested | Yes: search to dashboard; findings grouped by question, not pooled | Yes: SNOMED CT, RxNorm, ATC | Yes: a quote for every finding, checked against the source | Yes: an update screens and extracts new records only (not evaluated here) | Code to be released openly; about US$1 per paper in model fees for the extract stage |

Features were read from each system’s documentation or publication on December 19 and 24, 2026 (Supplementary Table S1). “Not stated” means that the source does not say. ATC, Anatomical Therapeutic Chemical classification; LLM, large language model; MeSH, Medical Subject Headings; PICO, population, intervention, comparator and outcome.

**Table 2.** Steps of Living Evidence: what the platform does, what the researcher does, and the safeguard at each step

| Step | What the platform does | What the researcher does | Safeguard |
|---|---|---|---|
| **Find** | | | |
| 1. Protocol | Drafts the PICOS, eligibility criteria and PubMed query from the research question | Edits and confirms them | Nothing is searched before the researcher confirms |
| 2. Find & screen | Searches PubMed, and ClinicalTrials.gov if the protocol admits trials; removes duplicate records; filters by study design; judges title and abstract; checks each citation against PubMed and Crossref | Looks through the decisions; includes or excludes any study by hand | A model failure never excludes a record; uncertain inclusions are flagged; unverified citations are held back |
| 3. Full text | Retrieves open copies and lists the papers without one | Uploads the missing files | Nothing is extracted from an abstract alone |

| Step | What the platform does | What the researcher does | Safeguard |
| --- | --- | --- | --- |
| **Extract** | | | |
| 4. Extract | Drafts findings with their quotes, checks each against the source, and sets repeats of one estimate aside; matches the results stated in the abstract with the findings | Looks at flagged findings; corrects them against the paper; adds by hand a result the check shows is missing | Findings that fail the check are kept and flagged; possible repeats are listed, never merged; if a paper prints two values for one result, the dashboard names both; a result in the abstract without a finding is listed |
| **Synthesize** | | | |
| 5. Standardize terms | Assigns SNOMED CT, RxNorm and ATC concepts to populations, drugs and outcomes | Settles the terms that the models could not | Models choose among retrieved concepts and never write codes; the original wording is kept |
| 6. Classify estimates | Records each estimate’s type of analysis, adjustment and direction | Corrects a classification where needed | What the models cannot tell is marked as unclear |
| 7. Group by question | Forms the clinical questions and selects one estimate per study by fixed rules | Chooses the topic profile, which defines the groups | No model is used; the selecting rule is recorded; types of ratio are kept apart |
| 8. Dashboard | Shows the studies of each question side by side, with estimates and quotes | Judges the evidence; shares the project | Nothing is pooled |
| **Keep current** | | | |
| Refresh | Repeats the search for new records and takes them through the steps | Starts it when an update is due | Stored findings, codes and decisions are kept |

Models in this study, by their OpenRouter identifiers: screening, extraction and source check, claude-haiku-4.5 and gemini-3-flash-preview, with claude-sonnet-4.6 as adjudicator; image reading, gemini-3-flash-preview and claude-sonnet-4.6; terms and classification, gpt-6-luna and claude-haiku-5.5, with gpt-6.1-terra as adjudicator; completeness check, fixed rules, with claude-sonnet-4.6 for the results they cannot match. All were called at a temperature of 0. Supplementary Methods 3 to 7 give the settings, and Prompts P1 to P14 in the Supplementary Material give the prompts. ATC, Anatomical Therapeutic Chemical classification; LLM, large language model; PICOS, population, intervention, comparator, outcomes and study design.

## **Table 3.** Accuracy of the evaluated steps against their reference standards, by stage

| Stage and measure | Reference standard | n/N | Result (95% CI) |
| --- | --- | --- | --- |
| **Find: screening** | Two reviewers, 371 records | | |
| Sensitivity | | 102/125 | 81.6% (73.9%-87.4%) |

| Stage and measure | Reference standard | n/N | Result (95% CI) |
| --- | --- | --- | --- |
| Specificity | | 239/246 | 97.2% (94.2%-98.6%) |
| Precision | | 102/109 | 93.6% (87.3%-96.9%) |
| F1 | | | 87.2% |
| **Extract: development papers (n = 5)** | Annotated estimates | | |
| Recall, estimates available to the platform | | 199/201 | 99.0% |
| Recall, all reference estimates | | 199/248 | 80.2% |
| **Extract: test papers with one reference annotator (n = 15)** | Annotated estimates | | |
| Recall, estimates available to the platform | | 359/404 | 88.9% (71.9%-98.6%) |
| Recall, main analyses available to the platform | | 203/232 | 87.5% (67.1%-99.0%) |
| Recall, all reference estimates | | 359/768 | 46.7% (20.8%-90.1%) |
| Recall, estimates available, earlier version (October 2026) | | 168/404 | 41.6% (24.8%-70.4%) |
| Precision, findings matched to a reference estimate (lower bound) | | 359/587 | 61.2% |
| Labels rated as naming the same thing (population, intervention, comparator, outcome) | Two models and an adjudicator | 356-359/359 | 99.2%-100% |
| **Extract: test papers with four annotators (n = 5)** | Each annotator in turn | | |
| Recall of the platform, estimates available | | 250/332 | 75.3% |
| Recall of the other annotators, estimates available | | 675/996 | 67.8% |
| **Extract: source check** | | | |
| Findings confirmed | None (share of all findings) | 3,504/3,565 | 98.3% |
| **Synthesize: coding, labels decided by the adjudicator (earlier run)** | Two reviewers, 20 codes | | |
| Codes accepted | | 17/20 | 85.0% (64.0%-94.8%) |

| Stage and measure | Reference standard | n/N | Result (95% CI) |
| --- | --- | --- | --- |
| Agreement between reviewers before consensus | | 30/34 options | 88.2%; kappa 0.44, AC1 0.85 |

F1 is the harmonic mean of sensitivity and precision. Main analyses are the estimates that the annotator had not recorded as a subgroup or sensitivity analysis. The development papers were used to tune the prompts, so their results are shown without CIs. CIs for extraction recall come from a bootstrap that resamples papers, and the other CIs are Wilson intervals. Precision from matched findings alone is a lower bound, because annotators did not record every estimate in papers with large tables. The coding check used labels from a coding run on the October 2026 extraction, before the adjudicator prompt was revised, and agreement is counted over the options that both reviewers rated. AC1 is less affected than kappa when most ratings fall into one category. For the two test papers that two people had annotated, the reference record was chosen before scoring.

**Figure 1.** Stages, steps and shared parts of Living Evidence. Eight steps in three stages run from the protocol to the dashboard, and every step writes to one project store. Markers show whether a step relies on language models, on fixed rules or on a decision by the researcher. In a living update (Refresh, dashed line) the search is repeated, and only new studies are screened and extracted. ATC, Anatomical Therapeutic Chemical classification; PICOS, population, intervention, comparator, outcomes and study design.

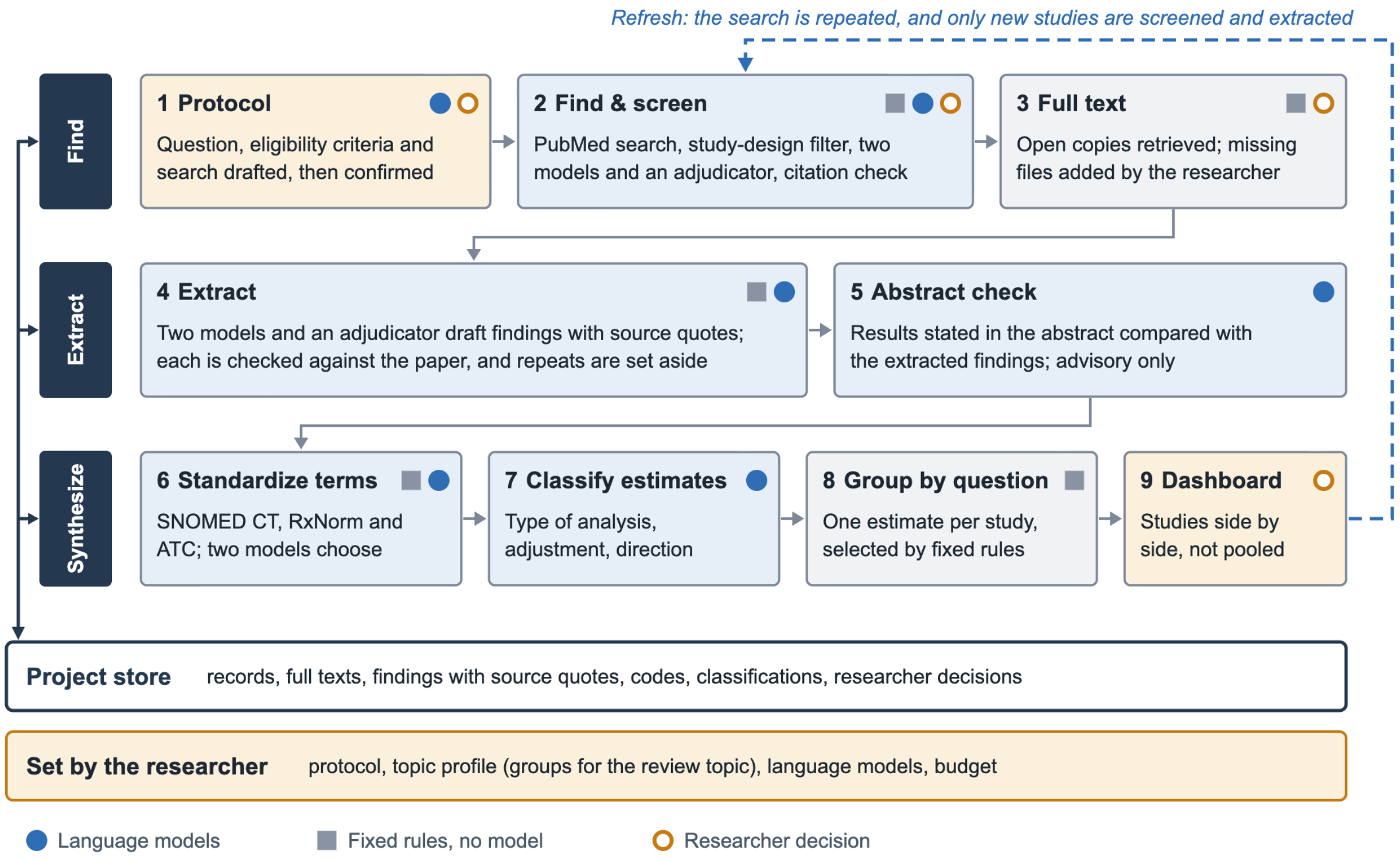

**Figure 2.** Flow of records, studies and findings through the platform in the use case, with the human reference standard for each evaluated step. The PubMed search was run on August 31, 2026. Shaded boxes are steps decided by language models.

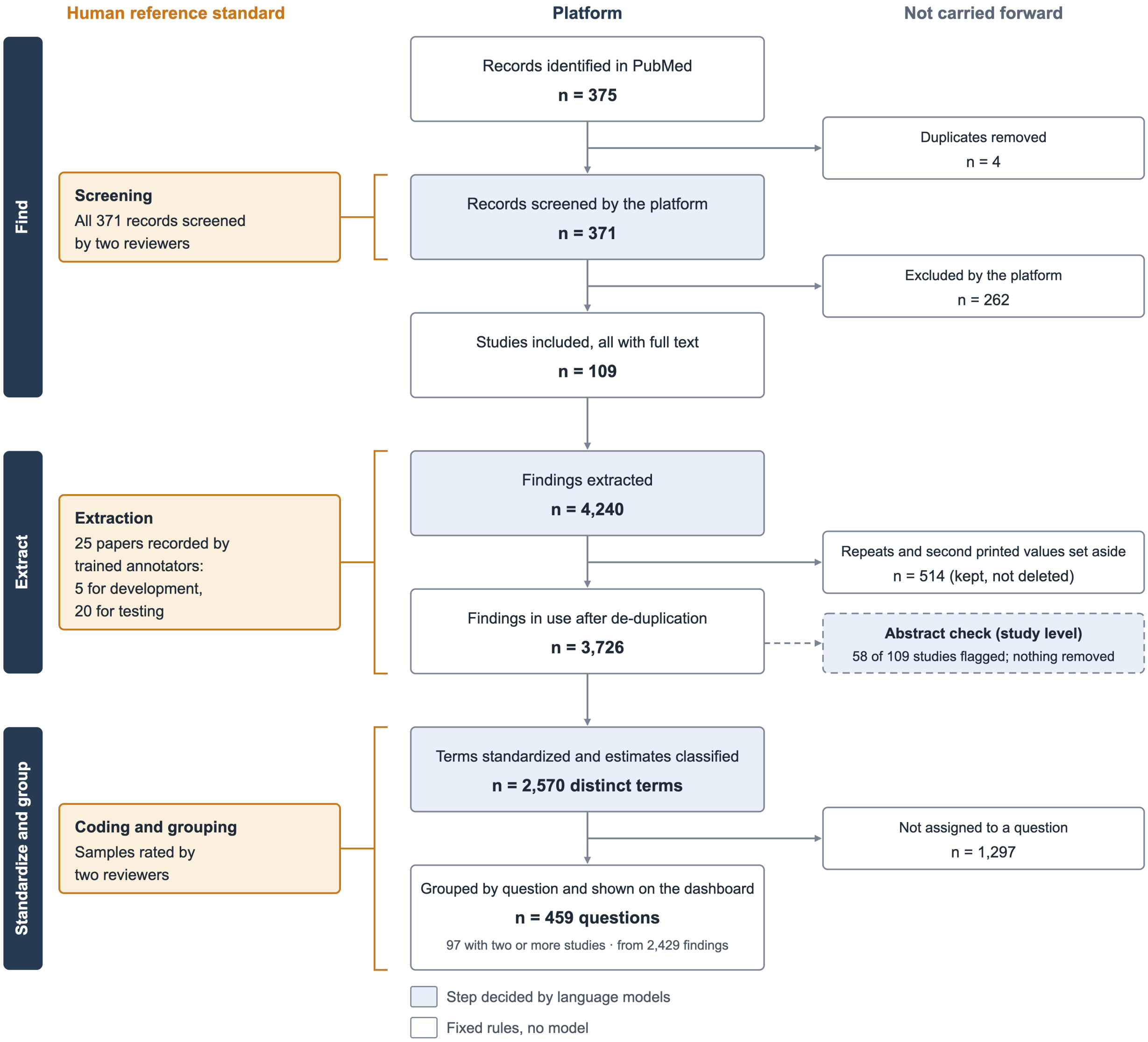

**Figure 3.** The platform as a fifth annotator on the five test papers with four annotators. Each annotator served in turn as the reference. The filled dot is the platform’s recall against that annotator, and the open dots are each other annotator’s recall against the same reference, pooled over the five papers. Left, all estimates available to the platform; right, main analyses only. Annotators are numbered arbitrarily.

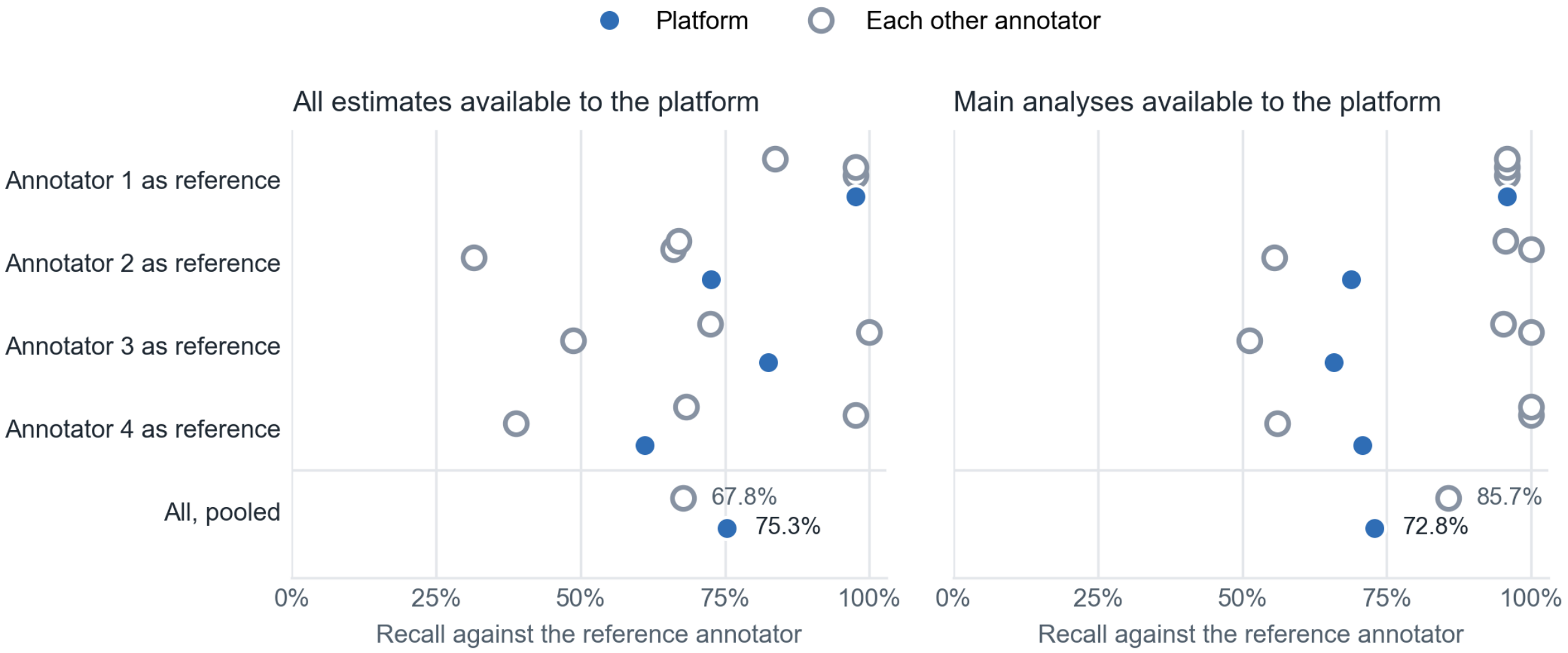

**Figure 4.** Dashboard view of one clinical question in the use case, showing one estimate per study with the rule that selected it and the source quote.

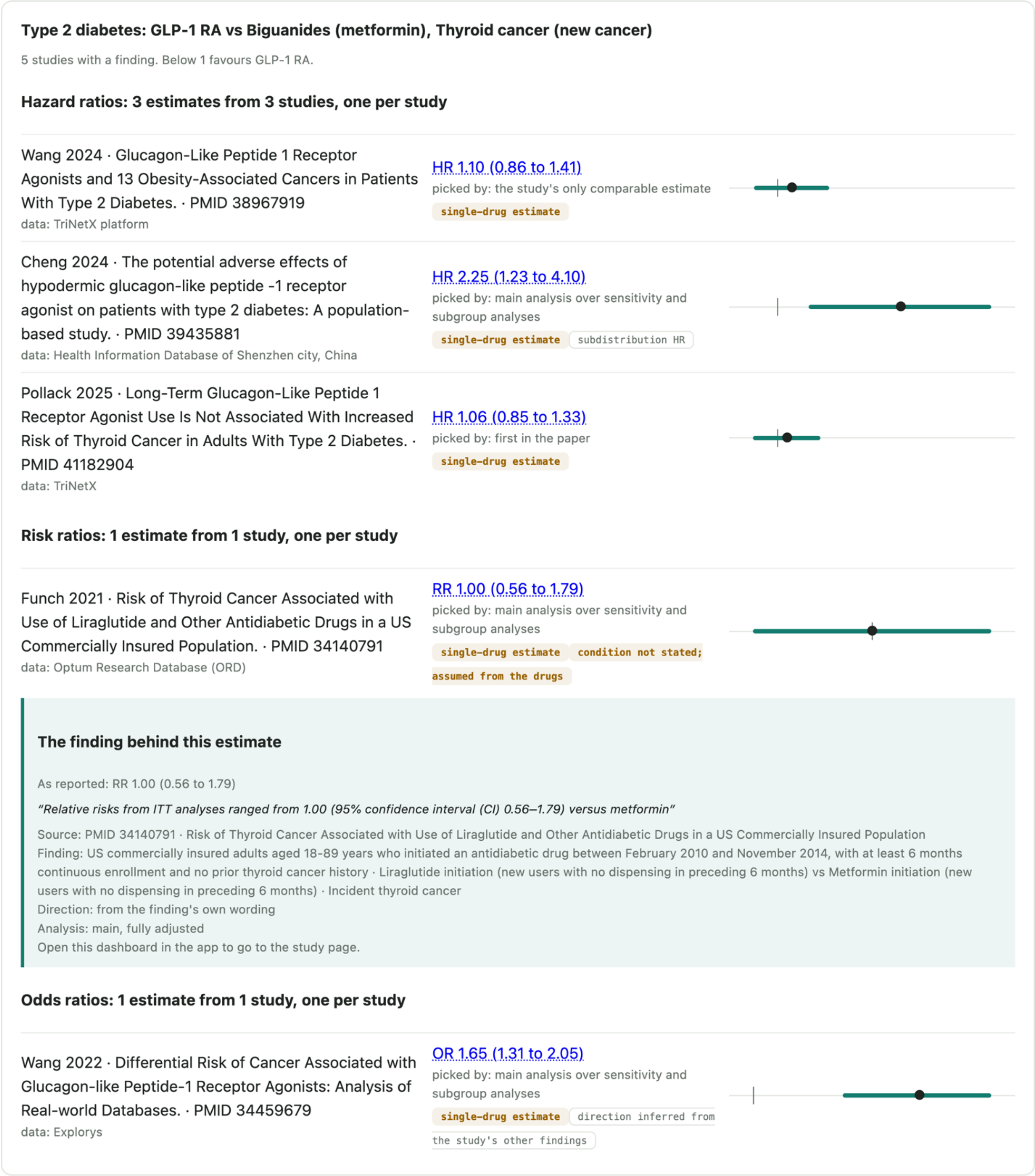

# REFERENCES

1. Borah R, Brown AW, Capers PL, et al. Analysis of the time and workers needed to conduct systematic reviews of medical interventions using data from the PROSPERO registry. *BMJ Open*. 2017;7(2):e012545.

2. Shojania KG, Sampson M, Ansari MT, et al. How quickly do systematic reviews go out of date? A survival analysis. *Ann Intern Med*. 2007;147(4):224-33.

3. Elliott JH, Turner T, Clavisi O, et al. Living systematic reviews: an emerging opportunity to narrow the evidence-practice gap. *PLoS Med*. 2014;11(2):e1001603.

4. Elliott JH, Synnot A, Turner T, et al. Living systematic review: 1. Introduction-the why, what, when, and how. *J Clin Epidemiol*. 2017;91:23-30.

5. Brooker J, Synnot A, McDonald S, et al. *Guidance for the Production and Publication of Cochrane Living Systematic Reviews: Cochrane Reviews in Living Mode*. Version 1.0. Cochrane; 2019. Accessed December 19, 2026. https://resources.cochrane.org/sites/default/files/uploads/inline-files/Transform/201912_LSR_Revised_Guidance.pdf

6. Akl EA, Khabsa J, Iannizzi C, et al. Extension of the PRISMA 2020 statement for living systematic reviews (PRISMA-LSR): checklist and explanation. *BMJ*. 2024;387:e079183.

7. Bezin J, Gouverneur A, Pénichon M, et al. GLP-1 Receptor Agonists and the Risk of Thyroid Cancer. *Diabetes Care*. 2023;46(2):384-390.

8. Pasternak B, Wintzell V, Hviid A, et al. Glucagon-like peptide 1 receptor agonist use and risk of thyroid cancer: Scandinavian cohort study. *BMJ*. 2024;385:e078225.

9. Ouzzani M, Hammady H, Fedorowicz Z, et al. Rayyan-a web and mobile app for systematic reviews. *Syst Rev*. 2016;5(1):210.

10. van de Schoot R, de Bruin J, Schram R, et al. An open source machine learning framework for efficient and transparent systematic reviews. *Nat Mach Intell*. 2021;3(2):125-133.

11. Marshall IJ, Kuiper J, Wallace BC. RobotReviewer: evaluation of a system for automatically assessing bias in clinical trials. *J Am Med Inform Assoc*. 2016;23(1):193-201.

12. Marshall IJ, Nye B, Kuiper J, et al. Trialstreamer: A living, automatically updated database of clinical trial reports. *J Am Med Inform Assoc*. 2020;27(12):1903-1912.

13. Verdugo-Paiva F, Vergara C, Ávila C, et al. COVID-19 Living Overview of Evidence repository is highly comprehensive and can be used as a single source for COVID-19 studies. *J Clin Epidemiol.* 2022;149:195-202.

14. Jonnalagadda SR, Goyal P, Huffman MD. Automating data extraction in systematic reviews: a systematic review. *Syst Rev*. 2015;4:78.

15. Marshall IJ, Wallace BC. Toward systematic review automation: a practical guide to using machine learning tools in research synthesis. *Syst Rev*. 2019;8(1):163.

16. Gartlehner G, Kahwati L, Hilscher R, et al. Data extraction for evidence synthesis using a large language model: A proof-of-concept study. *Res Synth Methods*. 2024;15(4):576-589.

17. Gartlehner G, Kugley S, Crotty K, et al. Artificial Intelligence-Assisted Data Extraction With a Large Language Model: A Study Within Reviews. *Ann Intern Med*. 2025;178(12):1763-1771.

18. Khan MA, Ayub U, Naqvi SAA, et al. Collaborative large language models for automated data extraction in living systematic reviews. *J Am Med Inform Assoc*. 2025;32(4):638-647.

19. Wang Z, Cao L, Danek B, et al. Accelerating clinical evidence synthesis with large language models. *NPJ Digit Med*. 2025;8(1):509.

20. Cao C, Arora R, Cento P, et al. Automation of systematic reviews with large language models. *medRxiv*. Preprint posted online 2025; version 4, May 4, 2026. doi:10.1101/2025.06.13.25329541

21. Yisha Z, Sun J, Yang K, et al. Application of large language models in data extraction from population-based observational epidemiology studies: a proof-of-concept study. *AI Evid Based Med*. 2026;1(2):67-75. doi:10.1097/ai9.0000000000000016

22. Covidence systematic review software. Veritas Health Innovation. Accessed December 19, 2026. https://www.covidence.org

23. Nested Knowledge. Documentation. Accessed December 19, 2026. https://about.nested-knowledge.com/docs/

24. Elicit. Systematic reviews in Elicit. Accessed December 19, 2026. https://support.elicit.com/en/articles/14759154-systematic-reviews-in-elicit

25. Elicit. Routines. Accessed December 24, 2026. https://elicit.com/solutions/routines

26. otto-SR. Otto Labs Inc. Accessed December 24, 2026. https://www.ottosr.com

27. Shi X, Zhao W, Chen T, et al. Evidence triangulator: using large language models to extract and synthesize causal evidence across study designs. *Nat Commun*. 2025;16(1):7355.

28. Hernán MA, Robins JM. Using Big Data to Emulate a Target Trial When a Randomized Trial Is Not Available. *Am J Epidemiol*. 2016;183(8):758-64.

29. Dekkers OM, Vandenbroucke JP, Cevallos M, et al. COSMOS-E: Guidance on conducting systematic reviews and meta-analyses of observational studies of etiology. *PLoS Med*. 2019;16(2):e1002742.

30. Reich C, Ostropolets A, Ryan P, et al. OHDSI Standardized Vocabularies-a large-scale centralized reference ontology for international data harmonization. *J Am Med Inform Assoc*. 2024;31(3):583-590.

31. Hripcsak G, Duke JD, Shah NH, et al. Observational Health Data Sciences and Informatics (OHDSI): Opportunities for Observational Researchers. *Stud Health Technol Inform*. 2015;216:574-8.

32. Soroush A, Glicksberg BS, Zimlichman E, et al. Large Language Models Are Poor Medical Coders - Benchmarking of Medical Code Querying. *NEJM AI*. 2024;1(5):AIdbp2300040.

33. Lee H, Choi S, Kim D, et al. Development and Validation of Human-AI Collaborative Workflow in SNOMED CT Mapping of Bilingual Clinical Text. *J Med Syst*. 2026;50(1):141.

34. Lieberum JL, Toews M, Metzendorf MI, et al. Large language models for conducting systematic reviews: on the rise, but not yet ready for use-a scoping review. *J Clin Epidemiol*. 2025;181:111746.

35. Konet A, Thomas I, Gartlehner G, et al. Performance of two large language models for data extraction in evidence synthesis. *Res Synth Methods*. 2024;15(5):818-824.

36. Campbell M, McKenzie JE, Sowden A, et al. Synthesis without meta-analysis (SWiM) in systematic reviews: reporting guideline. *BMJ*. 2020;368:l6890.

37. Stroup DF, Berlin JA, Morton SC, et al. Meta-analysis of observational studies in epidemiology: a proposal for reporting. *JAMA*. 2000;283(15):2008-12.

38. Gallifant J, Afshar M, Ameen S, et al. The TRIPOD-LLM reporting guideline for studies using large language models. *Nat Med*. 2025;31(1):60-69.

39. Flemyng E, Noel-Storr A, Macura B, et al. Position Statement on Artificial Intelligence (AI) Use in Evidence Synthesis Across Cochrane, the Campbell Collaboration, JBI, and the Collaboration for Environmental Evidence 2025. *Campbell Syst Rev*. 2025;21(4):e70074.

40. Page MJ, McKenzie JE, Bossuyt PM, et al. The PRISMA 2020 statement: an updated guideline for reporting systematic reviews. *BMJ*. 2021;372:n71.

41. Hripcsak G, Rothschild AS. Agreement, the f-measure, and reliability in information retrieval. *J Am Med Inform Assoc*. 2005;12(3):296-8.

42. Mathes T, Klaßen P, Pieper D. Frequency of data extraction errors and methods to increase data extraction quality: a methodological review. *BMC Med Res Methodol*. 2017;17(1):152.

43. Buscemi N, Hartling L, Vandermeer B, et al. Single data extraction generated more errors than double data extraction in systematic reviews. *J Clin Epidemiol*. 2006;59(7):697-703.

44. Cohen J. A coefficient of agreement for nominal scales. *Educ Psychol Meas*. 1960;20(1):37-46.

45. Gwet KL. Computing inter-rater reliability and its variance in the presence of high agreement. *Br J Math Stat Psychol*. 2008;61(Pt 1):29-48.

46. Field CA, Welsh AH. Bootstrapping clustered data. *J R Stat Soc Series B Stat Methodol*. 2007;69(3):369-390.

47. Lai H, Sousa-Pinto B, Cao C, et al. Large language models for systematic reviews were reported to perform well but rarely with verifiable safeguards: a cross-sectional study. *J Clin Epidemiol*. 2026;197:112383.